# Low-count Whole-body PET Denoising with a Residual-scaled Diffusion Bridge (ReSPET)

Zibing Wang, Mojtaba Safari, Shansong Wang, Mingzhe Hu, Xiaofeng Yang*

Department of Radiation and Cellular Oncology, University of Chicago, Chicago, IL, USA.

*xfyang@uchicago.edu

## Abstract

**Objective:** Low-count positron emission tomography (PET) reduces radiation dose or scan time but degrades image quality and quantification. Many diffusion-based denoisers start sampling from pure Gaussian noise and use the low-count image only as a conditioning input. ReSPET is a residual-scaled diffusion bridge for recovering full-count whole-body PET images: sampling starts from the low-count image itself, and the injected noise is scaled by the pixel-wise residual between the low-count and full-count images, a heuristic proxy for spatially varying degradation.

**Approach:** ReSPET learns the conditional distribution of the full-count image given the low-count image, and sampling starts from the low-count image. We used whole-body $^{18}$F-FDG PET scans of 961 patients from the Ultra-low Dose PET (UDPET) challenge, acquired on two total-body scanners (Quadra and uExplorer). Low-count images (five levels, 1%–25% of full count) were generated from the same acquisition. We trained one 2D coronal model per count level, with patient-level splitting and 177 test patients. ReSPET was compared with U-Net, SwinIR, CycleGAN and the generalized Ornstein–Uhlenbeck bridge (GOUB) using patient-level peak signal-to-noise ratio (PSNR), structural similarity index (SSIM) and normalized mean absolute error (NMAE).

**Main results:** ReSPET achieved the best PSNR, SSIM and NMAE at every count level. At 1%, its PSNR and SSIM were 1.72 dB and 0.019 higher than the strongest baseline (SwinIR), and NMAE was about 24% lower. Margins shrank at higher counts; at 25%, the PSNR difference from U-Net (0.02 dB) was not statistically significant.

**Significance:** ReSPET improved fidelity, mainly at very low counts, with few sampling steps. Quantitative accuracy and lesion detectability were not assessed and need further evaluation before clinical use.

# 1. Introduction

Positron emission tomography (PET) is a widely used molecular imaging modality that provides quantitative information on physiological and biochemical processes in vivo, and it plays an essential role in oncological diagnosis, staging, and treatment monitoring(Ebner 2025). However, its image quality is fundamentally limited by the number of detected coincidence events, which depends on the injected activity, the acquisition time, and the scanner sensitivity (Smith, Zwezerijnen et al. 2025). Reducing the activity or shortening the scan can improve patient safety, comfort, and clinical throughput. However, it also lowers the counting statistics, which increases image noise, reduces lesion conspicuity, and may compromise quantitative accuracy. Therefore, recovering full-count image quality from low-count acquisitions is an important research problem.

Conventional denoising filters, such as Gaussian filtering, bilateral filtering(Hofheinz, Langner et al. 2011) and non-local means (Dutta, Leahy et al. 2013), suppress noise at the cost of fine structural detail. Deep learning has substantially improved this trade-off by using convolutional networks (Tan, Xue et al. 2026), generative adversarial networks (Zhou, Schaefferkoetter et al. 2020), and Transformers (Azimi, Felfelian et al. 2025), and recent networks can also handle variable dose reduction factors (Yang, Zhou et al. 2026). However, under extremely low-count conditions, these methods still find it difficult to balance noise suppression and structural fidelity. This motivates generative restoration frameworks such as diffusion probabilistic models.

Diffusion probabilistic models (Ho, Jain et al. 2020, Song, Meng et al. 2021) learn to reverse a gradual noising process, and they have recently been applied to PET denoising (Gong, Johnson et al. 2024, Yu 2025, Gao, Xie et al. 2026, Xie 2026). However, standard formulations start sampling from Gaussian noise, need many iterative steps, and use the low-count image only as a conditioning input (Gong, Johnson et al. 2024, Yu 2025, Xie 2026), not as the starting state of the reverse process. Diffusion bridges address this problem by connecting the low-count and full-count images directly, so that generation starts from the observation instead of pure noise (Sections 2.2 and 2.3).

However, in a standard diffusion or bridge process, the injected noise is spatially uniform, while the degradation of a low-count PET image arises mainly from Poisson-distributed counts, whose variance grows with the local expected counts, and is further shaped by the reconstruction, so that it varies across the image (Barrett, Wilson et al. 1994, Bousse, Kandarpa et al. 2024). The residual diffusion bridge model (RDBM) (Wang, Zhang et al. 2026) was originally proposed for general image restoration. It scales the noise with the pixel-wise residual between the two endpoints, so that the noise amplitude tends to follow the spatial variation of the degradation. Because the residual is a single realized difference between the two images and contains both noise and structural error, it serves only as a heuristic proxy for this variation. ReSPET adapts this formulation to low-count whole-body PET denoising.

The main contributions of this work are as follows:

(1) We formulate low-count PET denoising as learning the conditional distribution of the full-count image given its low-count counterpart, motivated by the Poisson counting process of PET acquisition. This formulation motivates the use of a diffusion bridge that starts from the low-count image and uses spatially varying noise.

(2) We adapt RDBM (Wang, Zhang et al. 2026) to low-count whole-body PET denoising, which we refer to as ReSPET. The reverse process starts from the observed low-count image, the noise is scaled by the pixel-wise residual between the two endpoints, and inference needs 10 deterministic sampling steps.

(3) We evaluate ReSPET on whole-body $^{18}F$-FDG PET scans of 961 patients at five count levels (1% to 25% of the full count) and compare it with four representative baselines based on a convolutional network, a Transformer, a generative adversarial network and a diffusion bridge. The evaluation uses a patient-level data split, the peak signal-to-noise ratio (PSNR), the structural similarity index (SSIM) and the normalized mean absolute error (NMAE), and paired patient-level statistical tests with Holm correction.

(4) We illustrate how the residual-scaled noise behaves in regions with different residual magnitudes (a property of the model by construction, not evidence of its benefit), and we characterize where ReSPET helps most: the gain over the strongest baseline is largest at 1% and 2% of the full count and much smaller at 5% and above.

The rest of this paper is organized as follows. Section 2 reviews the related work, Section 3 describes the method, the dataset and the evaluation, Section 4 presents the results, Section 5 discusses them and the limitations of the current evaluation, including the lack of quantitative-accuracy and lesion-level assessment, and Section 6 concludes the paper.

## 2. Related work

### 2.1. Deep learning for low-count PET denoising

Early deep learning methods for low-dose PET learned a direct mapping from the low-count image to the full-count image. Wang et al. (Wang, Yu et al. 2018) used 3D conditional generative adversarial networks (GANs) to estimate full-dose brain PET images from low-dose images, and Lei et al. (Lei, Dong et al. 2019) applied a cycle-consistent GAN to whole-body PET acquired with one eighth of the counts. Ouyang et al. (Ouyang, Chen et al. 2019) combined a GAN with feature matching and a task-specific perceptual loss to reduce hallucinated structures in ultra-low-dose amyloid PET, and Zhou et al. (Zhou, Schaefferkoetter et al. 2020) trained a CycleGAN in a supervised manner for low-dose FDG PET denoising. Convolutional networks are still widely used, for example a time-guided dual-encoder ResUNet (Tan, Xue et al. 2026). In addition, Transformer-based networks were proposed for low-dose PET at varying count levels (Azimi, Felfelian et al. 2025), and a universal network was proposed to denoise PET images at different dose reduction factors (Yang, Zhou et al. 2026). Most of these methods are trained with pixel-wise or adversarial losses and give one deterministic estimate. At very low counts, they still have to trade noise suppression against structural fidelity, and adversarial training may create structures that are not present in the reference image (Ouyang, Chen et al. 2019).

### 2.2. Diffusion models for PET denoising

Diffusion models (Ho, Jain et al. 2020, Song, Meng et al. 2021) generate images by reversing a gradual noising process, and they are now widely used in medical imaging (Kazerouni, Aghdam et al. 2023). For PET denoising, Gong et al. (Gong, Johnson et al. 2024) conditioned a denoising diffusion probabilistic model (DDPM) on the low-count PET image and on anatomical priors. Yu et al. (Yu 2025) extended diffusion-based denoising to 3D whole-body PET and evaluated it across scanners, tracers and dose levels, and the dose-aware model DDPET-3D (Xie 2026) was designed for varying count levels. To reduce the sampling cost, Pan et al. (Pan, Abouei et al. 2024) proposed a PET consistency model that maps noisy samples directly to full-dose whole-body PET images. Closest to our setting, Gao et al. (Gao, Xie et al. 2026) proposed a count-aware diffusion bridge with autoregressive inference, which connects the low-count and standard-count image distributions directly. In most of the other methods, sampling still starts from Gaussian noise, and the low-count image is used only as a condition of the network. Therefore, many sampling steps are often needed, and the observation itself is not used as the starting point of generation.

### 2.3. Diffusion bridges for image restoration

Diffusion bridges build a stochastic process between two given images or distributions, so that the reverse process can start from the degraded image instead of pure noise. IR-SDE (Luo, Gustafsson et al. 2023) models the degradation with a mean-reverting stochastic differential equation (SDE) that moves a high-quality image toward its low-quality counterpart with a fixed level of Gaussian noise, and it learns the corresponding reverse-time SDE with a neural network. GOUB (Yue, Peng et al. 2024) applies Doob’s $h$-transform to a generalized Ornstein–Uhlenbeck process, so that the process ends exactly at the low-quality image. I²SB (Liu, Vahdat et al. 2023) constructs a tractable Schrödinger bridge between the degraded and clean image distributions, and denoising diffusion bridge models (DDBMs) (Zhou, Lou et al. 2024) learn the score of a diffusion bridge between paired distributions. Residual-based formulations have also been explored. ResShift (Yue, Wang et al. 2023) shifts the residual between the low- and high-resolution images along a Markov chain, which reduces the number of sampling steps. RDBM (Wang, Zhang et al. 2026) further scales the injected noise by the pixel-wise residual between the two endpoints, so that the noise is large where the degradation is large and small where it is small. To the best of our knowledge, residual-modulated diffusion bridges have not yet been evaluated for low-count whole-body PET, where the noise level changes strongly across the body.

## 3. Materials and methods

### 3.1. PET denoising problem formulation

Low-dose PET reduces the radiation exposure, but fewer photons are detected. PET denoising aims to recover a full-count image from such a low-count reconstruction. The randomness of both images comes from the way PET data are acquired. Each image is reconstructed from photon counts that follow a Poisson distribution (Bousse, Kandarpa et al. 2024):

$$\acute{y}_i(x) = \tau[Px]_i + r_i, y_i \sim \text{Poisson}(\acute{y}_i(x)), (1)$$

where $x$ is the tracer activity image, $\acute{y}_i$ and $y_i$ are the expected and measured counts along line of response $i$, $P$ is the system matrix (including attenuation and normalization), $\tau$ is the acquisition time, and $r_i$ denotes the expected scatter and random coincidences during the acquisition. Therefore, every reconstructed image inherits the randomness of its counts.

This holds for both images in a training pair. Let $x_0$ denote the full-count scan and $\mu$ the low-count image of the same subject. While the true activity $x$ is never observed, $x_0$ is itself one realization and serves as the reference. The low-count image $\mu$ is reconstructed from only part of the counts that form $x_0$, namely the counts collected over a shorter acquisition time $\tau_{LC} < \tau_{FC}$ within the full acquisition, where $\tau_{FC}$ is the acquisition time of the full-count scan. Which counts are included in this part is random, so even with $x_0$ fixed, a repeated low-count acquisition would yield a different $\mu$. Therefore, $\mu$ is described by a distribution conditioned on $x_0$:

$$\mu \sim p(\mu \vee x_0). (2)$$

In other words, the low-count image is a random degradation of the full-count image, and its randomness comes from the reduced number of counts. Thus, recovering $x_0$ from $\mu$ can be naturally formulated as learning the conditional distribution

$$p(x_0 \vee \mu). (3)$$

Diffusion models are suitable for this formulation, because they learn a conditional distribution by gradually reversing a stochastic corruption. However, a standard diffusion model starts generation from pure Gaussian noise, while in PET denoising the low-count image $\mu$ is already a structured observation that shares the anatomy and tracer distribution of $x_0$. A diffusion bridge removes this mismatch by pinning the process to $\mu$ as one endpoint, so that generation starts from the observed low-count image. Moreover, the noise injected by a standard diffusion process is spatially uniform, but the degradation in Eq. (2) is not, because PET noise is spatially non-stationary (Barrett, Wilson et al. 1994, Bousse, Kandarpa et al. 2024). By scaling the noise of the bridge with the pixel-wise residual between the two endpoints, the noise amplitude can follow this spatial variation, while the signal-to-noise progression stays synchronized across all pixels.

### 3.2. Diffusion modeling fundamentals

Score-based diffusion models are based on the classical result that the time reversal of a diffusion process is again a diffusion process (Anderson 1982). A forward SDE

$$d x_t = f(x_t, t) dt + g(t) d w_t (4)$$

gradually perturbs a data sample $x_0 \sim p_{data}$ into $x_T \sim p_{prior}$, where $f(\cdot, t)$ and $g(t)$ denote the drift and diffusion coefficients and $w_t$ is a standard Wiener process (Song, Sohl-Dickstein et al. 2021). Anderson (Anderson 1982) showed that the time reversal of Eq. (4) is also an SDE with the following form, and samples are generated by simulating it from $t = T$ back to $t = 0$:

$$d x_t = \left[ f(x_t, t) - g^2(t) \nabla_{x_t} logp(x_t) \right] dt + g(t) d \acute{w}_t , (5)$$

in which $\acute{w}_t$ is a reverse-time Wiener process and $\nabla_{x_t} logp(x_t)$ is the score of the marginal density**.**

This result implies that the forward and reverse processes have the same marginal distributions. To recover $x_t$ through the reverse process, we only need the score function $\nabla_{x_t} logp(x_t)$ we learned this with a neural network trained on samples from the forward process, and then we use it to carry out the reverse process.

Under mild regularity conditions, the same marginals can also be produced by a deterministic probability flow ordinary differential equation (ODE) (Song, Sohl-Dickstein et al. 2021):

$$d x_t = \left[ f(x_t, t) - \frac{1}{2} g^2(t) \nabla_{x_t} logp(x_t) \right] dt . (6)$$

In addition to reversing the forward process, we can also steer it toward a chosen endpoint. Doob’s $h$-transform (Doob 1984) conditions Eq. (4) so that it arrives at a prescribed point $\mu$ at time $T$:

$$d x_t = \left[ f(x_t, t) + g^2(t) h(x_t, t, \mu, T) \right] dt + g(t) d w_t , (7)$$

with $h(x_t, t, \mu, T) = \nabla_{x_t} logp(x_T = \mu \vee x_t)$. When both $x_0$ and $x_T = \mu$ are pinned in this way, the resulting process is called a diffusion bridge.

### 3.3. Residual-scaled diffusion bridge

ReSPET (Residual-Scaled diffusion bridge for PET) is a conditional diffusion bridge between the full-count image $x_0$ and the low-count image $\mu$, in which the injected noise is scaled by the pixel-wise residual between the two images (Fig. 1). It combines the PET-specific conditional formulation in Section 3.1 with a training configuration designed for paired full-count and low-count slices and a 10-step sampler. Its bridge process, residual-scaled noise mechanism and network architecture follow the residual diffusion bridge model (RDBM) (Wang, Zhang et al. 2026), originally proposed for general image restoration, while the formulation, training and inference are adapted to low-count PET denoising.

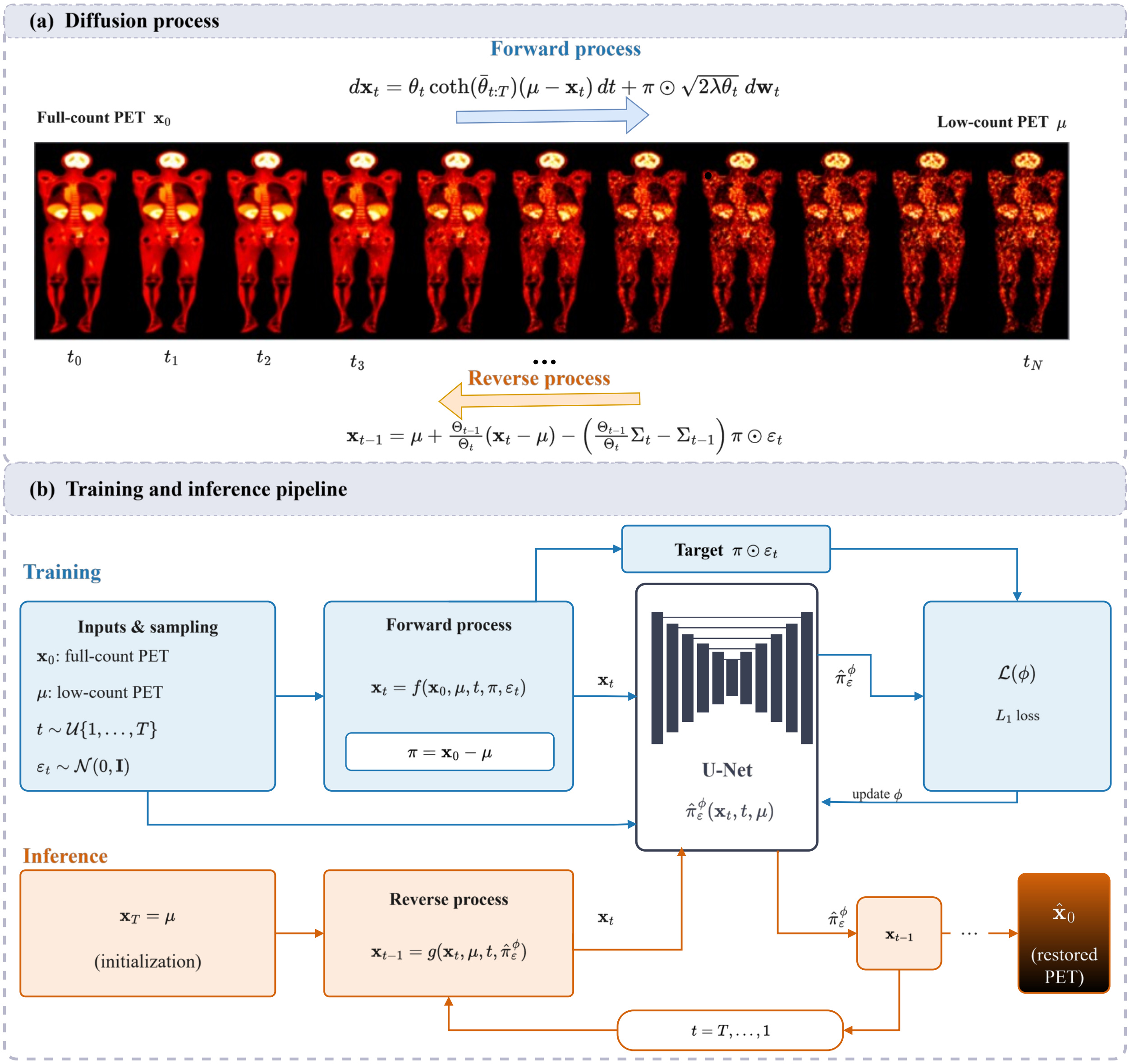

**Figure** *1* **(a) Residual diffusion bridge for low-count PET denoising.** The forward process (blue) bridges the full-count image $x_0$ and the low-count image $\mu$, with noise scaled by the residual gap $\pi = x_0 - \mu$. The reverse process (orange) starts from $\mu$ and recovers $x_0$ step by step, using the network prediction of $\pi \odot \varepsilon_t$ at inference**. (b) Training and inference pipeline.** The model is trained on inputs generated by the forward process, and at inference it drives each step of the reverse process. In training, $\mathbf{x_t}$ is sampled in closed form from the forward bridge using the residual $\boldsymbol{\pi} = \mathbf{x}_0 - \boldsymbol{\mu}$, and a U-Net predicts $\boldsymbol{\pi} \odot \boldsymbol{\varepsilon}_\mathbf{t}$ from ($\mathbf{x_t}$, t, $\boldsymbol{\mu}$) under an $L_1$ loss. At inference, sampling starts from $x_T = \boldsymbol{\mu}$, and the reverse process is iterated from $t = T$ to 1 using the U-Net prediction to give the restored image $\hat{\mathbf{x}}_0$.

Similar to IR-SDE (Luo, Gustafsson et al. 2023) and GOUB (Yue, Peng et al. 2024), ReSPET builds its forward process on the Ornstein-Uhlenbeck (OU) process (Uhlenbeck and Ornstein 1930), a Gauss–Markov process that reverts toward a fixed mean $\mu$:

$$d x_t = \theta_t \left(\mu - x_t\right) dt + \sigma_t \, d w_t, \left(8\right)$$

where $\theta_t$ and $\sigma_t$ are time-dependent drift and diffusion coefficients. ReSPET generalizes Eq. (8) by introducing the *residual gap* between the two endpoints, $\pi = x_0 - \mu$, as a modulation of the noise:

$$d x_t = \theta_t \left( \mu - x_t \right) dt + \pi \odot \sigma_t \, d w_t , \left( 9 \right)$$

where $\odot$ denotes the element-wise product. Applying Doob’s $h$-transform (Eq. (7)) to pin $x_T = \mu$, under a fixed diffusion-to-drift ratio $\lambda = \sigma_t^2 / \left( 2 \theta_t \right)$, yields the residual diffusion bridge (Wang, Zhang et al. 2026):

$$d x_t = \theta_t \coth \left( \acute{\theta}_{t:T} \right) \left( \mu - x_t \right) dt + \pi \odot \sqrt{2 \lambda \theta_t} \, d w_t , \left( 10 \right)$$

where $\acute{\theta}_{s:t} = \int\limits_s^t \theta_z \, dz$.

**Marginal distribution and reverse process:** Like the OU process, Eq. (10) has an analytical Gaussian solution at every $t \in \left[ 0 , T \right]$once $x_0$ is given. Its mean follows from the ODE of the drift term, and its covariance follows from the Itô isometry (Wang, Zhang et al. 2026), which gives

$$q \left( x_t \vee x_0 , \mu \right) = N \left( \mu + \left( x_0 - \mu \right) \Theta_t , \Sigma_t^2 diag \left( \pi^2 \right) \right) , \left( 11 \right)$$

$$\Theta_t = \frac{\sinh \left( \acute{\theta}_{t:T} \right)}{\sinh \left( \acute{\theta}_{0:T} \right)} , \Sigma_t^2 = 2 \lambda \frac{\sinh \left( \acute{\theta}_{0:t} \right) \sinh \left( \acute{\theta}_{t:T} \right)}{\sinh \left( \acute{\theta}_{0:T} \right)} .$$

Equivalently, $x_t = \mu + \left( x_0 - \mu \right) \Theta_t + \Sigma_t \pi \odot \epsilon_t$ with $\epsilon_t \sim N \left( 0 , I \right)$. This form shows that $\boldsymbol{\pi}$ synchronizes the diffusion across pixels. The mean deviation $\pi \Theta_t$ and the noise standard deviation $\Sigma_t \vee \pi |$ are both proportional to $\boldsymbol{\pi}$, so their ratio $\Theta_t / \Sigma_t$ is the same at every pixel. Therefore, pixels with large and small residual gaps share the same signal-to-noise progression, while the noise amplitude still changes spatially with $\pi |$, as shown in Fig. 2.

On a discretized time grid, let $t - 1$ denote the grid point preceding $t$. Writing Eq. (11) at the two adjacent times and reusing the same noise realization $\epsilon_t$ yields the deterministic reverse update

$$x_{t-1} = \mu + \frac{\Theta_{t-1}}{\Theta_t} \left( x_t - \mu \right) - \left( \frac{\Theta_{t-1}}{\Theta_t} \Sigma_t - \Sigma_{t-1} \right) \pi \odot \epsilon_t . \left( 12 \right)$$

**Training objective:** Eq. (12) contains two quantities that are unavailable at inference, namely the residual gap $\pi$ and the noise $\epsilon_t$. We therefore train a neural network $\pi_\epsilon^\phi \left( x_t , t , \mu \right)$ so that the learned reverse transition $p_\phi \left( x_{t-1} \vee x_t , \mu \right)$ matches the true transition at every step (Wang, Zhang et al. 2026):

$$L = E_t D_{KL} \left( q \left( x_{t-1} \vee x_t , x_0 , \mu \right) \parallel p_\phi \left( x_{t-1} \vee x_t , \mu \right) \right) . \left( 13 \right)$$

Since both transitions are Gaussian with a shared variance, minimizing the Kullback–Leibler (KL) divergence reduces to matching their means, which by Eq. (12) amounts to predicting the residual-modulated noise $\pi \odot \epsilon_t$. Following Wang et al. (Wang, Zhang et al. 2026), we use the L1 norm:

$$L \left( \phi \right) = E_{x_0 , \mu , t , \epsilon_t} \left[ \left\| \pi_\epsilon^\phi \left( x_t , t , \mu \right) - \left( x_0 - \mu \right) \odot \epsilon_t \right\|_1 \right] , \left( 14 \right)$$

where $t \sim U \left\{ 1 , \ldots , T \right\}$, $x_t$ is drawn directly from Eq. (11). Because $x_t$ is sampled in closed form (as shown in Fig. 1(b)), training requires no simulation of the SDE.

**Sampling:** At inference, only the low-count PET image $\mu$ is available. Starting from $x_T = \mu$,we iterate Eq. (12) backward over $N = 10$ steps, replacing $\pi \odot \varepsilon_t$ with the network prediction $\pi_\varepsilon^\varphi \left( x_t , t , \mu \right)$. Because $\Theta_T = 0$ makes Eq. (12) singular at $t = T$, the first step is set to $x_{T-1} = \mu$, following Wang et al. (Wang, Zhang et al. 2026). As in the probability flow ODE of Eq. (6), reusing $\varepsilon_t$ keeps every intermediate state consistent with the marginal in Eq. (11) without injecting new noise. Therefore, the sampler is deterministic. Although the model is trained to represent the conditional distribution in Eq. (3) through the marginals in Eq. (11), a given $\mu$ always maps to the same estimate $\hat{x}_0$. Thus, each input gives a single point estimate, and $p(x_0|\mu)$ itself is not sampled at inference. The inference process is shown in Fig. 1(b).

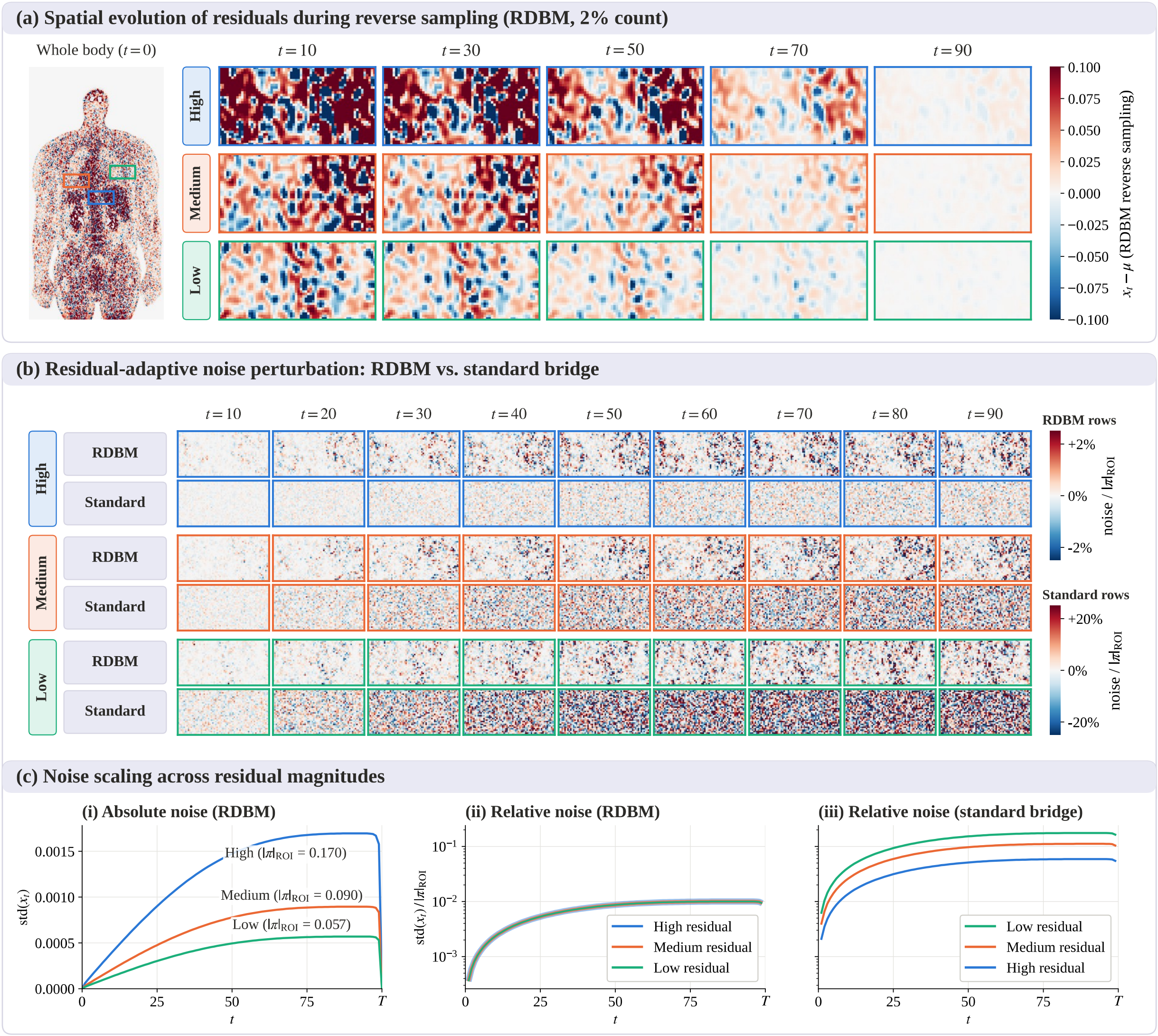

**Figure** *2* Residual-adaptive noise in ReSPET. (a) The residual $\mathbf{x_t} - \boldsymbol{\mu}$ during reverse sampling (2% count) in three ROIs with high, medium and low residual levels. (b) The noise term at each step, normalized by the ROI residual size $|\pi|_{ROI}$. ReSPET scales the noise by the pixel-wise residual, so the relative noise is the same in every ROI, whereas a standard bridge ($\boldsymbol{\pi} \equiv 1$) applies the same noise level at every position regardless of the residual. (c) Noise scaling across residual magnitudes: the absolute noise of ReSPET follows $|\pi|_{ROI}$ (i) and its relative noise is identical across ROIs (ii), while the relative noise of the standard bridge varies with the residual level (iii).

## 3.4. Dataset

ReSPET was evaluated on a large whole-body low-count PET dataset of paired coronal slices. Each slice has a full-count reference and low-count counterparts at five count levels, namely 25%, 10%, 5%, 2% and 1% of the full count, which correspond to dose reduction factors of 4, 10, 20, 50 and 100, respectively.

Specifically, we used the training set of the Ultra-low Dose PET (UDPET) imaging challenge dataset (Xue, Wang et al. 2026) and split it into our own training, validation and test subsets. The UDPET training set consists of total-body $^{18}$F-FDG PET scans acquired on a Siemens Biograph Vision Quadra (Inselspital, Bern) and a United Imaging uExplorer (Ruijin Hospital, Shanghai). All scans were acquired in list mode, and low-count images were generated by reconstructing counts from a time window at the midpoint of the acquisition, so that the low-count and full-count images are spatially aligned. Quadra images were reconstructed with ordered-subset expectation maximization (OSEM) (Hudson and Larkin 1994) (point-spread function (PSF) and time-of-flight (TOF) modeling, 4 iterations, 5 subsets, 2 mm Gaussian filter; voxel size 1.650 × 1.650 × 5.000 mm) and uExplorer images with 3D iterative TOF-PSF OSEM without post-filtering (voxel size 1.667 × 1.667 × 2.886 mm). Normalization, attenuation, scatter and random corrections were applied; CT images are not provided in the dataset. Each slice is stored with one array per count level together with the full-count array.

The dataset was split at the patient level, so that no patient appears in more than one subset. The training, validation and test sets contain 713, 71 and 177 patients, corresponding to 61,716, 6,420 axial and 15,146 coronal slices, respectively.

## 3.5. Implementation details

Each slice was normalized independently by dividing it by the 99.5th percentile of its positive voxels (this percentile was set to at least 1.0) and then clipping the result to [0, 1]. The low-count input and the full-count target were normalized separately. For diffusion-based models, the normalized images were further mapped to $[-1, 1]$.

ReSPET uses a conditional U-Net (Ronneberger, Fischer et al. 2015) as the denoiser, with a base width of 64 and channel multipliers of (1, 2, 4, 8). It takes a single-channel input and is conditioned on the low-count slice $\mu$ and the time step. The bridge contains $T = 100$ steps with a cosine-type $\theta_t$ schedule (Nichol and Dhariwal 2021) and $\lambda = 10^{-4}$ in the forward process. The Adam optimizer (Kingma and Ba 2015) was used with a learning rate of $8 \times 10^{-5}$ and $(\beta_1, \beta_2) = (0.9, 0.99)$, together with an exponential moving average (EMA) (Polyak and Juditsky 1992, Nichol and Dhariwal 2021) of decay 0.995 and gradient-norm clipping (Pascanu, Mikolov et al. 2013) at 1.0. Training lasted 30 epochs with an effective batch size of 4, which was achieved by gradient accumulation over single slices. Slices were fed at their full resolution without cropping. At inference, 10 sampling steps were run from the low-count image using the closed-form reverse update. All hyperparameters and checkpoints were selected on the validation set only, and the test set was evaluated once for each final model.

## 3.6. Comparison methods

We compared ReSPET with four representative baselines including U-Net (Ronneberger, Fischer et al. 2015) (regression with a convolutional neural network), SwinIR (Liang, Cao et al. 2021) (Transformer-based restoration), CycleGAN (Zhu, Park et al. 2017) (GAN-based image translation) and GOUB (Yue, Peng et al. 2024) (diffusion bridge). All methods were trained on the same data, with a separate model for each count level, using the official or standard implementations. GOUB used $T = 100$ reverse-SDE sampling steps with a cosine noise schedule, whereas ReSPET used 10 sampling steps. Because the sampler (stochastic vs. deterministic) and the number of steps differ, differences between GOUB and ReSPET cannot be attributed to the noise scaling alone. Statistical significance was assessed with the corrected Wilcoxon signed-rank test (Wilcoxon 1945), as described in Section 3.8.

## 3.7. Evaluation metrics

Performance was evaluated in terms of image fidelity, structural similarity and reconstruction error, using the peak signal-to-noise ratio (PSNR), the structural similarity index (SSIM) (Wang, Bovik et al. 2004) and the normalized mean absolute error (NMAE). All metrics were computed at the patient level, that is, for each test patient and each count level separately. Here, normalized means the intensity scale on which the error is computed; it does not mean a division by the signal magnitude. Let $\hat{x}_0$ be the restored volume (the stack of restored coronal slices of a patient) and $x_0$ the corresponding full-count reference, both on the normalized scale described in Section 3.5, and let $\Omega$ be the set of all voxels of the patient. The NMAE is defined as

$$NMAE = \frac{1}{|\Omega|} \sum_{v \in \Omega} \left| \hat{x}_0(v) - x_0(v) \right| (15)$$

Because the intensities lie in [0, 1], NMAE is dimensionless. It is the mean absolute error pooled over all slices of the patient and expressed as a fraction of the slice-wise normalization factor of the reference (up to clipping). For example, an NMAE of 0.0074 corresponds to an average deviation of about 0.74% of that factor. The PSNR is based on the mean squared error (MSE) over $\Omega$,

and is defined as

$$PSNR = 10 \log_{10} \left( \frac{L^2}{MSE} \right) (16)$$

$$MSE = \frac{1}{|\Omega|} \sum_{v \in \Omega} \left( \hat{x}_0(v) - x_0(v) \right)^2$$

where L is the data range, which equals 1 for the normalized images. The SSIM is computed over local windows as

$$SSIM(p, q) = \frac{(2 m_p m_q + c_1)(2 \sigma_{pq} + c_2)}{(m_p^2 + m_q^2 + c_1)(\sigma_p^2 + \sigma_q^2 + c_2)} (17)$$

where p and q are corresponding local windows of $\hat{x}_0$ and $x_0$, m and $\sigma^2$ denote their means and variances, $\sigma_{pq}$ is their covariance, and $c_1 = (k_1 L)^2$ and $c_2 = (k_2 L)^2$ are small constants that stabilize the division ($k_1 = 0.01$, $k_2 = 0.03$). SSIM is computed on each 2D coronal slice using a 7 × 7 uniform sliding window over the whole slice, including the background, and it is averaged over all valid windows; no 3D window is used. The patient-level SSIM is the mean of the slice-level SSIM values over all slices of the patient. For the "Input" column, $\hat{x}_0$ is the unprocessed low-count input after its own slice-wise normalization. Thus, each metric gives one value per patient and count level; the values reported in Table 1 are the means over the test patients, and the same per-patient values are used in the Wilcoxon signed-rank test. Higher PSNR and SSIM and lower NMAE indicate a closer resemblance to the full-count image.

## 3.8. Statistical analysis

The analysis plan was fixed before the test results were computed. The unit of analysis was the patient: for each method, count level and metric, the slice-level values were averaged within each patient to give one value per patient, because slices from the same patient are correlated and treating them as independent samples would overstate the sample size and give misleadingly small P values. ReSPET was compared with each of the four baselines and with the unprocessed low-count input, which gives five comparisons per count level and metric. Each comparison used a two-sided Wilcoxon signed-rank test (Wilcoxon 1945) on the paired patient-level values of the 177 test patients. The paired design removes the differences in difficulty between patients. In addition, the rank-based test does not need a normality assumption and is robust to outlier patients, so the choice of the test did not depend on a normality pretest. Within each count level and metric, the P values of the five comparisons were adjusted with the Holm procedure (Holm 1979), and a difference was considered significant if the adjusted P was below 0.05. No further correction was applied across count levels or metrics.

**Table 1** Quantitative comparison of different methods for PET restoration at count levels from 1% to 25% of the full count. Input denotes the low-count PET without any restoration. PSNR (dB) and SSIM are higher-is-better (↑), and NMAE is lower-is-better (↓). The best result is shown in bold. * Significantly better than all comparison methods (two-sided Wilcoxon signed-rank test on paired patient-level values, Holm-adjusted $P < 0.05$). $p_{max}$: largest Holm-adjusted P value among the five comparisons of ReSPET with Input, U-Net, CycleGAN, SwinIR and GOUB; values below 0.001 are shown as < 0.001. Values are mean ± SD over the 177 test patients. NMAE values are shown multiplied by 100 ($\times 10^{-2}$), so that 0.74 means 0.0074.

| | | Input | U-Net | CycleGAN | SwinIR | GOUB | ReSPET | $p_{max}$ |
|---|---|---|---|---|---|---|---|---|
| 1% | PSNR ↑ | 24.96 ± 2.28 | 31.24 ± 2.50 | 31.17 ± 2.22 | 31.85 ± 2.33 | 31.68 ± 2.24 | **33.57 ± 2.08*** | < 0.001 |
| | SSIM ↑ | 0.78 ± 0.04 | 0.92 ± 0.03 | 0.91 ± 0.03 | 0.92 ± 0.03 | 0.91 ± 0.03 | **0.94 ± 0.02*** | < 0.001 |
| | NMAE ↓ | 2.26 ± 0.84 | 1.16 ± 0.50 | 1.06 ± 0.38 | 0.97 ± 0.41 | 0.99 ± 0.35 | **0.74 ± 0.25*** | < 0.001 |
| 2% | PSNR ↑ | 28.53 ± 2.63 | 34.30 ± 2.57 | 33.52 ± 2.26 | 34.42 ± 2.30 | 33.56 ± 2.24 | **35.70 ± 2.25*** | < 0.001 |
| | SSIM ↑ | 0.84 ± 0.04 | 0.95 ± 0.02 | 0.93 ± 0.02 | 0.95 ± 0.02 | 0.93 ± 0.02 | **0.96 ± 0.02*** | < 0.001 |
| | NMAE ↓ | 1.54 ± 0.60 | 0.80 ± 0.36 | 0.79 ± 0.28 | 0.71 ± 0.27 | 0.83 ± 0.28 | **0.60 ± 0.22*** | < 0.001 |
| 5% | PSNR ↑ | 32.80 ± 2.77 | 37.33 ± 2.57 | 36.45 ± 2.37 | 37.26 ± 2.30 | 35.74 ± 2.21 | **37.67 ± 2.27*** | < 0.001 |
| | SSIM ↑ | 0.90 ± 0.03 | 0.96 ± 0.02 | 0.95 ± 0.02 | 0.96 ± 0.01 | 0.94 ± 0.02 | **0.97 ± 0.01*** | < 0.001 |
| | NMAE ↓ | 0.95 ± 0.37 | 0.54 ± 0.23 | 0.58 ± 0.21 | 0.51 ± 0.18 | 0.67 ± 0.21 | **0.49 ± 0.17*** | < 0.001 |
| 10% | PSNR ↑ | 35.75 ± 2.79 | 39.31 ± 2.57 | 38.33 ± 2.43 | 39.23 ± 2.38 | 37.20 ± 2.25 | **39.71 ± 2.46*** | < 0.001 |
| | SSIM ↑ | 0.94 ± 0.02 | 0.97 ± 0.01 | 0.97 ± 0.01 | 0.97 ± 0.01 | 0.95 ± 0.02 | **0.98 ± 0.01*** | < 0.001 |
| | NMAE ↓ | 0.68 ± 0.27 | 0.43 ± 0.17 | 0.47 ± 0.17 | 0.41 ± 0.15 | 0.58 ± 0.18 | **0.39 ± 0.14*** | < 0.001 |
| 25% | PSNR ↑ | 40.15 ± 2.84 | 42.38 ± 2.69 | 41.35 ± 2.57 | 40.81 ± 2.34 | 39.64 ± 2.37 | **42.40 ± 2.63** | 0.155 |
| | SSIM ↑ | 0.97 ± 0.01 | 0.98 ± 0.01 | 0.98 ± 0.01 | 0.98 ± 0.01 | 0.97 ± 0.01 | **0.98 ± 0.01*** | < 0.001 |
| | NMAE ↓ | 0.40 ± 0.16 | 0.30 ± 0.12 | 0.34 ± 0.12 | 0.35 ± 0.13 | 0.46 ± 0.14 | **0.29 ± 0.11*** | < 0.001 |

# 4. Results

## 4.1. Quantitative comparison and statistical analysis

Overall, ReSPET achieves the best quantitative performance across all count levels, with its advantage concentrated in the low-count regime. As summarized in Table 1, ReSPET obtains the highest PSNR and SSIM and the lowest NMAE at every count level from 1% to 25%. In the paired patient-level tests, ReSPET differed significantly from the comparison methods in 74 of the 75 comparisons (all Holm-adjusted $P < 0.001$). The only exception was the PSNR difference from U-Net at 25% (Holm-adjusted $P = 0.155$). Differences of this size at 5% and above (0.02 to 0.40 dB in PSNR over the best baseline) are small, and statistical significance does not by itself imply practical relevance.

The benefit of ReSPET is largest in the low-count regime. At 1%, ReSPET outperforms the strongest baseline (SwinIR) by 1.72 dB in PSNR and 0.019 in SSIM, and it improves on the low-count input by 8.61 dB and 0.164, respectively. At 2%, the PSNR gain over SwinIR, which is again the strongest baseline, is 1.28 dB. At 5% and 10%, the strongest baseline is U-Net, and the margin is smaller (0.34 dB and 0.40 dB, respectively). At 25%, ReSPET and U-Net give almost the same PSNR (42.40 vs. 42.38 dB), and this difference is not statistically significant (Holm-adjusted $P = 0.155$).

NMAE shows the same trend. ReSPET gives the lowest error at every count level, and at 1% it reduces NMAE by about 24% compared with SwinIR (0.0074 vs. 0.0097).

It is also worth noting that the diffusion-bridge baseline GOUB can degrade inputs that are already relatively clean. At 25%, its PSNR (39.64 dB) is lower than that of the unprocessed low-count input (40.15 dB), its NMAE is higher, and its SSIM is not higher. In contrast, ReSPET, U-Net, SwinIR and CycleGAN stay better than the input at all count levels.

**Table 2** Holm-adjusted P values comparing ReSPET with each comparison method. Two-sided Wilcoxon signed-rank test on paired patient-level values ($n = 177$ patients), with Holm correction over the five comparisons within each count level and metric. n.s. (bold): not significant (adjusted $P \geq 0.05$); all other differences are significant. The values of $4.25 \times 10^{-30}$ are the smallest P value that the test can give with $n = 177$ (normal approximation, after Holm adjustment) and should be read as $P < 0.001$.

| Count level | Metric | Input | U-Net | SwinIR | CycleGAN | GOUB |
|---|---|---|---|---|---|---|
| 1% | PSNR | < 0.001 | < 0.001 | < 0.001 | < 0.001 | < 0.001 |
| | SSIM | < 0.001 | < 0.001 | < 0.001 | < 0.001 | < 0.001 |
| | NMAE | < 0.001 | < 0.001 | < 0.001 | < 0.001 | < 0.001 |
| 2% | PSNR | < 0.001 | < 0.001 | < 0.001 | < 0.001 | < 0.001 |
| | SSIM | < 0.001 | < 0.001 | < 0.001 | < 0.001 | < 0.001 |
| | NMAE | < 0.001 | < 0.001 | < 0.001 | < 0.001 | < 0.001 |
| 5% | PSNR | < 0.001 | < 0.001 | < 0.001 | < 0.001 | < 0.001 |
| | SSIM | < 0.001 | < 0.001 | < 0.001 | < 0.001 | < 0.001 |
| | NMAE | < 0.001 | < 0.001 | < 0.001 | < 0.001 | < 0.001 |
| 10% | PSNR | < 0.001 | < 0.001 | < 0.001 | < 0.001 | < 0.001 |
| | SSIM | < 0.001 | < 0.001 | < 0.001 | < 0.001 | < 0.001 |
| | NMAE | < 0.001 | < 0.001 | < 0.001 | < 0.001 | < 0.001 |
| 25% | PSNR | < 0.001 | 0.155 | < 0.001 | < 0.001 | < 0.001 |
| | SSIM | < 0.001 | < 0.001 | < 0.001 | < 0.001 | < 0.001 |
| | NMAE | < 0.001 | < 0.001 | < 0.001 | < 0.001 | < 0.001 |

## 4.2. Qualitative comparison

Visually, the restored images are consistent with the quantitative results on the displayed slices, which are illustrative only. The largest improvement of ReSPET is seen when the input is heavily degraded, and the difference from the full-count reference becomes small as the count level increases. Fig. 3 shows the results at all five count levels on a representative slice, together with the low-count input and the ground-truth scan. At the lowest counts (1% and 2%), the input is dominated by sparse, speckle-like noise, and the anatomy is hard to recognize except for a few hot spots. In contrast, ReSPET recovers smooth body contours and makes the brain, kidneys and spine recognizable, and the overall uptake pattern follows the full-count reference. At 2%, the restored image is somewhat smoother and appears to show slightly lower contrast than the full-count reference in small, faint structures. At 5% and 10%, noise remains visible in the input, particularly in soft tissue and bone, whereas the restored images suppress it while preserving high-uptake regions such as the kidneys and skeleton. At 25%, the input already contains most of the anatomical detail and the restored image is visually very close to the full-count reference, which is consistent with the smaller quantitative margin at higher counts in Table 1.

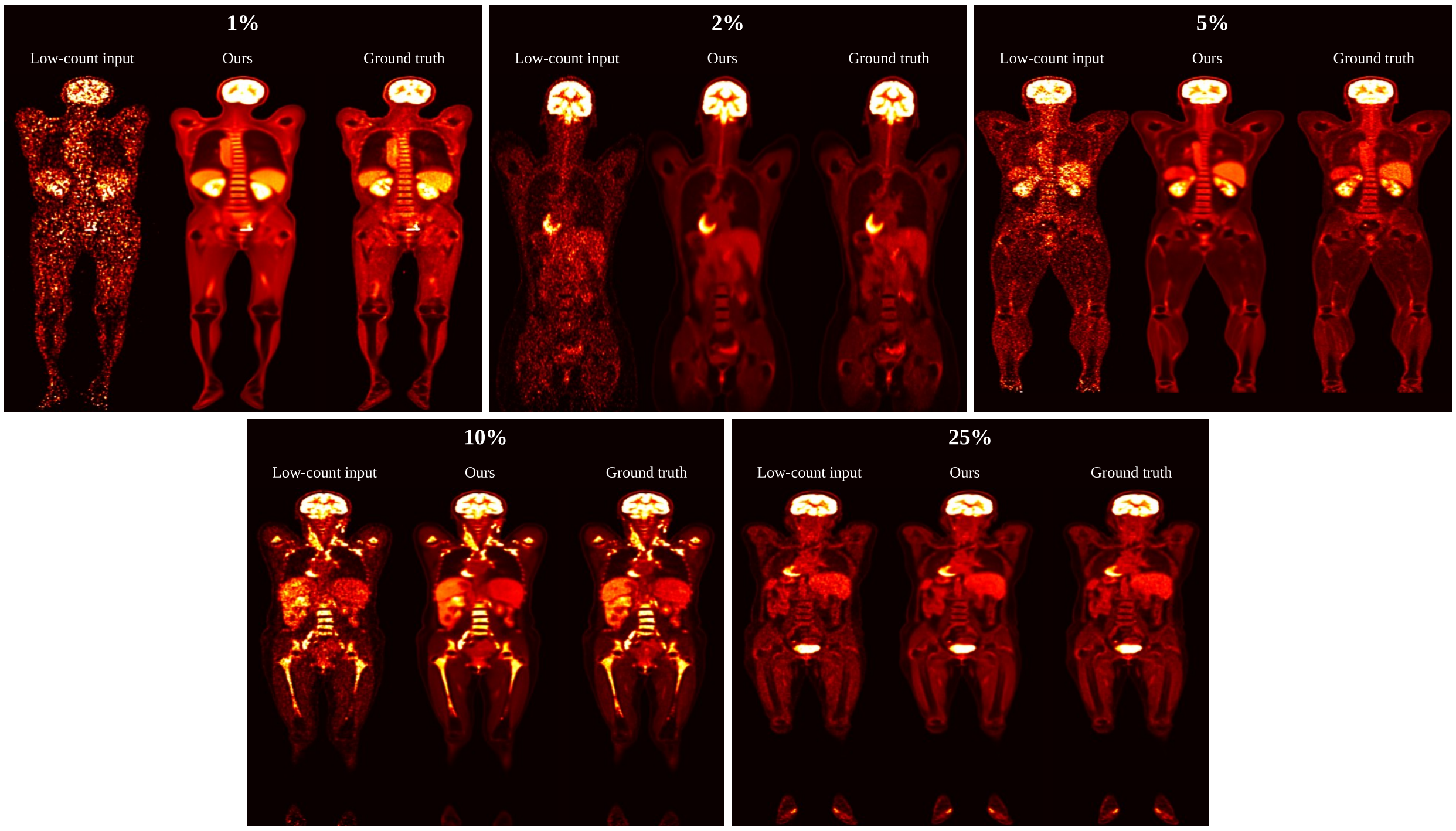

**Figure** 3 Qualitative comparison of the low-count input, the restored image from ReSPET, and the ground-truth (full-count) PET at the five count levels (1%, 2%, 5%, 10% and 25%). A coronal slice is shown for each count level on different patients, and each triplet is displayed with the same color scale.

The comparison with the other methods on individual slices shows a similar trend. ReSPET is better when the input is heavily degraded, and the differences between the methods become small as the count level increases. Fig. 4 shows all methods on a representative slice from 5 different patients at each of the five count levels, with the slice-level PSNR and SSIM given for each image. At 1%, the low-count input is dominated by noise (22.79 dB, 0.7434) and the anatomy is barely discernible. All methods suppress the noise, but ReSPET obtains the highest scores (31.83 dB, 0.9375), exceeding U-Net by 1.09 dB and the other baselines by 2.20 to 3.25 dB, and improving on the input by 9.04 dB. ReSPET also ranks first at 2% and 5%, where it reaches 39.02 dB / 0.9789 and 36.56 dB / 0.9556, respectively, ahead of the strongest baseline (SwinIR at 2%, 38.62 dB; U-Net at 5%, 36.32 dB). At 10%, ReSPET and U-Net perform almost the same (38.27 vs. 38.30 dB; 0.9808 vs. 0.9809), and SwinIR is close to them (38.05 dB). At 25%, the input already retains most of the anatomical detail, the zoomed-in regions of all methods closely resemble the full-count reference, and the scores converge. On this slice U-Net is slightly higher (44.16 dB), with ReSPET second (43.45 dB). GOUB is the least stable method. At 25% it reaches 40.77 dB, below the unprocessed input (42.09 dB), in line with Table 1, whereas ReSPET, U-Net, SwinIR and CycleGAN stay above the input at every count level. Overall, the gain of ReSPET over the input shrinks from 9.04 dB at 1% to 1.36 dB at 25%, which is consistent with Table 1: the benefit of restoration is greatest when the input is most degraded.

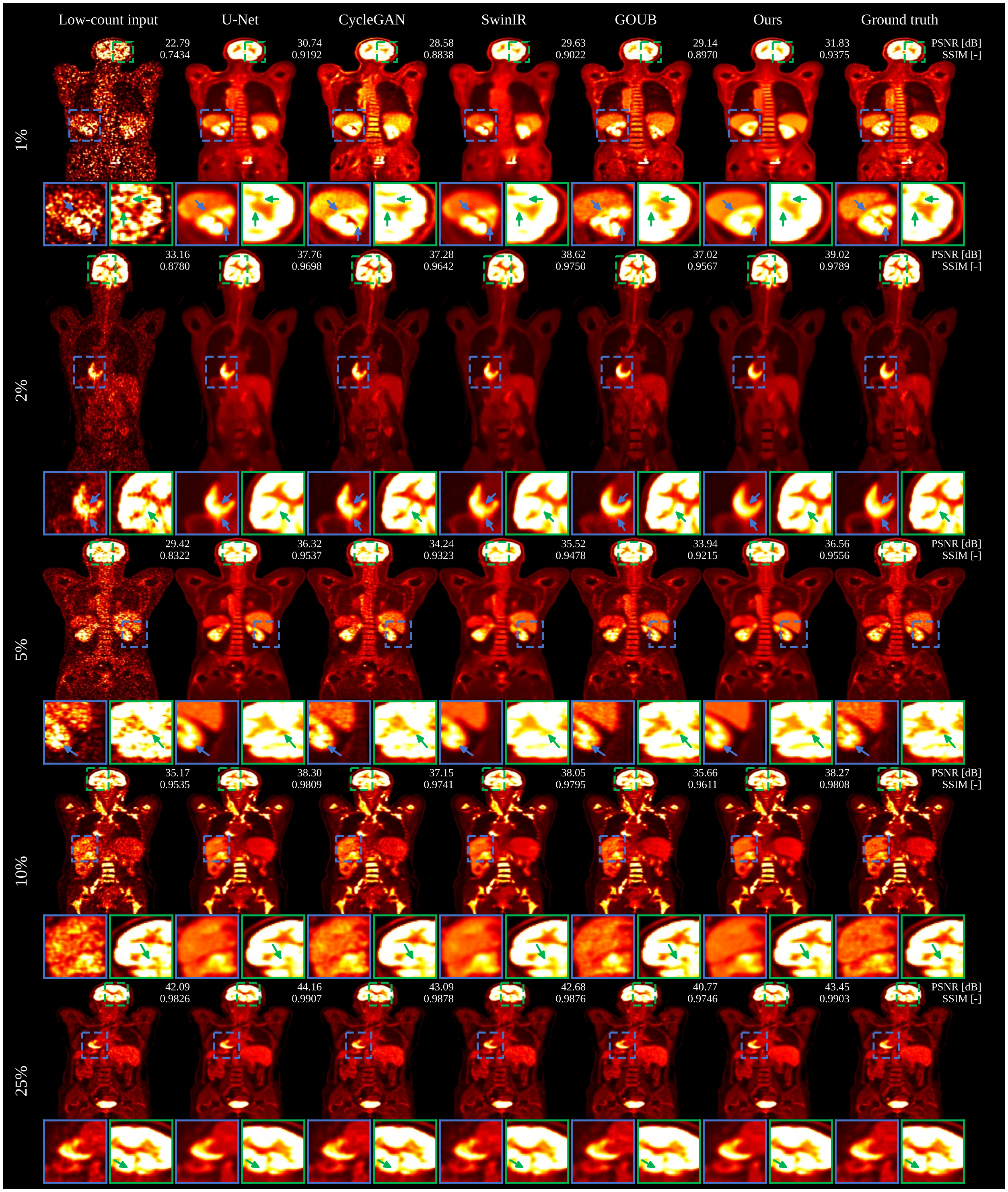

**Figure** *4* **Qualitative comparison of different methods at five count levels on different patients (rows: 1%, 2%, 5%, 10% and 25%).** From left to right: low-count input, U-Net, CycleGAN, SwinIR, GOUB, ReSPET and the full-count reference. The PSNR (dB) and SSIM of each slice with respect to the full-count reference are given at its upper right. Blue and green dashed boxes mark the regions of interest, and their enlarged views are shown below each slice in frames of the corresponding color. Arrows point to structures where the methods differ.

## 5. Discussion

In this work, we developed ReSPET, a residual-scaled diffusion bridge for low-count whole-body PET denoising. ReSPET formulates the task as learning the conditional distribution of the full-count image given its low-count counterpart. Its reverse process starts from the observed low-count image, the noise is scaled by the pixel-wise residual between the two endpoints, and inference needs 10 deterministic sampling steps. It adapts the residual diffusion bridge model (RDBM) (Wang, Zhang et al. 2026), originally proposed for general image restoration, to PET through a PET-specific formulation, a training configuration for paired full-count and low-count slices, and a few-step sampler. On a dataset of 961 patients (177 held out for testing) at five count levels, ReSPET achieved the highest PSNR and SSIM and the lowest NMAE at every level. The advantage was largest in the low-count regime: at 1% of the full count, ReSPET exceeded the strongest baseline (SwinIR) by 1.72 dB in PSNR and 0.019 in SSIM. As the count level increased, the margin became smaller and the methods gave similar results.

This pattern is consistent with the expectation that a learned prior can help more when the input is heavily degraded, while at higher counts the residual to be corrected is small. However, the differences at 5% to 25% are modest (0.02 to 0.40 dB over the best baseline), so the practical benefit of ReSPET is mainly at the lowest counts. Almost all of these differences are statistically significant in the paired patient-level tests, but with 177 patients, statistical significance alone does not show that differences of this size are clinically relevant. One possible reason for the advantage at low counts is the design of the bridge: the generation starts from the observed low-count image instead of pure noise, and the noise is scaled by the residual between the two endpoints, so that its amplitude follows the spatially non-stationary degradation. Fig. 2 illustrates this mechanism. However, we did not isolate its contribution by training a variant with uniform noise, so we consider it a motivated explanation rather than a demonstrated one.

Another observation is that the diffusion-bridge baseline GOUB gave a lower PSNR than the unprocessed input at the highest count level (25%), while ReSPET, U-Net, SwinIR and CycleGAN did not. This may reflect the stochastic 100-step sampler of GOUB, differences in training setup or hyperparameter tuning between the baselines and ReSPET, or errors introduced by the generative bridge that are larger than the noise it removes. However, a single baseline at a single count level is limited evidence, and we did not investigate the cause. In practice, inference with ReSPET uses 10 deterministic sampling steps, so it needs about ten network evaluations per slice, compared with one for U-Net and SwinIR.

A direct comparison with previous diffusion-based PET denoising studies (Gong, Johnson et al. 2024, Pan, Abouei et al. 2024, Yu 2025, Gao, Xie et al. 2026, Xie 2026) is difficult, because they used different datasets, tracers, count levels and intensity normalization, and some of them also evaluated SUV-based measures (Pan, Abouei et al. 2024). A fair comparison would require retraining these methods on the same data, which we leave for future work.

Several limitations should be noted. First, the evaluation is limited to image-fidelity metrics (PSNR, SSIM and NMAE) computed against the full-count reference. We did not assess whether quantitative PET measures, such as regional uptake, lesion contrast or lesion detectability, are preserved. The data are not SUV-calibrated and have no lesion annotations, and each slice was normalized independently, so absolute activity is not retained. Moreover, the input and the reference were normalized separately, so the restored image is on the normalized scale of the reference; to map it back to activity concentration in practice, the normalization factor would have to be estimated from the low-count input. Our results therefore support the claim that ReSPET produces images closer to the full-count reference, but not that it preserves quantitative accuracy or diagnostic performance. Both would need to be established before clinical use. Second, the low-count images were generated by down-sampling the same acquisition that produced the full-count reference, so the two share part of their counts and noise. This is common practice but may favor all methods, particularly at higher count levels, and the full-count reference is itself a noisy realization rather than a noise-free full-count reference. Third, the study uses a single dataset, 2D coronal slices and a separate model for each count level, so generalization to other scanners, tracers, acquisition protocols, 3D processing or a single model across count levels remains untested. In addition, the results come from one data split and one training run per model, so the statistical tests reflect test-set sampling only and not training variability, which may matter for the small differences at 5% and above. Processing 2D coronal slices may also cause inconsistencies between neighboring slices, which we did not evaluate in sagittal or axial views. Fourth, we did not run a controlled ablation that replaces the residual-scaled noise with uniform noise in the same architecture; GOUB differs from ReSPET in more than the noise term and cannot stand in for it, so the benefit of the residual-scaled noise remains untested. Finally, because the sampler is deterministic, each input maps to a single estimate and we did not exploit the generative formulation to quantify uncertainty.

In future work, we will evaluate quantitative accuracy and lesion detectability on calibrated and annotated data, isolate the contribution of the residual-scaled noise with a controlled ablation, extend ReSPET to 3D and to multiple tracers and scanners, and use stochastic sampling to provide uncertainty estimates together with the restored images.

## 6. Conclusions

We presented ReSPET, a residual-scaled diffusion bridge for low-count whole-body PET denoising, in which the reverse process starts from the low-count image and the injected noise is scaled by the pixel-wise residual between the two endpoints. On 177 test patients, ReSPET gave the best PSNR, SSIM and NMAE at all five count levels, with the clearest gains at 1% and 2% of the full count, and only small differences from the best baseline at 5% and above. It needs 10 deterministic sampling steps, about ten times the network evaluations of a single-pass network. ReSPET is therefore a promising option for very low-count PET, but its quantitative accuracy, lesion detectability and the contribution of the residual-scaled noise must still be evaluated before clinical use.

## Acknowledgements

This research is supported in part by the National Institutes of Health under Award Numbers 1R01HL183223, R01CA312132 and R01CA272991.

## Conflict of interest statement

The authors have no relevant conflicts of interest to disclose.

## Data availability statement

The PET data used in this study are from the UDPET challenge dataset (Xue, Wang et al. 2026), and access is subject to the data use terms of the challenge.